\documentclass[numberedrefs,preprint,turnofflinenumbers]{JASA-EL}

\newcommand{\jone}{j_{1,1}}
\newcommand{\abs}[1]{\lvert#1\rvert}

\begin{document}

\title{Passive network representation of the radiation impedance of an unflanged circular pipe}

\author{Ronald M. Aarts}
\email{r.m.aarts@tue.nl}
\correspondingauthor
\affiliation{Department of Electrical Engineering, Eindhoven University of Technology, Eindhoven 5600 MB, The Netherlands}

\date{\today}

\begin{abstract}
\noindent The radiation impedance of a rigid, unflanged circular pipe cannot be realized exactly by a finite
passive network, because it is not a rational function of frequency. Finite networks are given here: a mass, a
conductance, a resistance--inductance branch and $n$ resistance--inductance--capacitance branches, all in parallel. All elements are positive, so
the network is passive and stable, and the static mass and the low-frequency resistance are exact.
The elements are fitted to closed-form approximations of the reflection coefficient, so no Levine--Schwinger integrals are needed. With $n=5$ the impedance is reproduced, relative to the exact Levine--Schwinger values, to 0.07\,\% for $ka\le3.5$ and to 0.5\,\% over the
whole plane-wave range $0<ka<3.832$, with $k$ the wavenumber and $a$ the pipe radius.
\end{abstract}

\maketitle

\section{Introduction}
The radiation of sound from the open end of a rigid, unflanged circular pipe was solved exactly
by Levine and Schwinger (LS) for the range of plane-wave propagation, $0<ka<\jone=3.832$.\citep{Levine1948}
Their solution requires integrals for the reflection coefficient $R$ and the end correction $\ell$; compact approximations of $\abs{R}$, $\ell/a$ and the gain, and benchmark values, are given in
Ref.~\citenum{aarts2026pipe}.
For simulations in the time domain, and for circuit models of loudspeakers, horns and wind instruments, the radiation load is wanted as a lumped network that is passive, so that the simulation is stable, and accurate over
a prescribed bandwidth, not only at low frequency.
Such networks have been constructed for the radiation impedance of the baffled piston and of the horn,\citep{aarts2026pist} and for a spherical cap on a rigid sphere.\citep{aarts2026cap}
For the cap, every spherical mode has a rational impedance that is realized exactly as a finite Cauer ladder; for the piston, the impedance is not rational and the ladder is obtained from a continued fraction of increasing order.
Low-order parametric models, with stability checked, were fitted to the radiation from a portion of a sphere by H\'elie and Rodet.\citep{helie2003}
Passive circuit models of the propagation inside a narrow tube, including thermal and viscous losses, have been built in the same Cauer-network spirit, for the circular tube and for other cross sections;\citep{christensen2024} they describe the tube itself, not its open end, for which the network below is a termination.

For the unflanged pipe, Silva \emph{et al.}\ fitted causal rational approximations of the reflection coefficient to the LS results.\citep{Silva2009} Bilbao and Chick realized one of them as a passive circuit of four elements, an inductance, a capacitance and two resistances, for time-domain simulations of brass instruments,\citep{Bilbao2013} and remarked that more accurate positive-real fits to LS would be useful, but that simple Foster or Cauer structures would not suffice. They found it a good match over the playing range of brass instruments; its error in $Z/\rho c$ is about 3\,\% for $ka\le1$ and 15\,\% for $ka\le3.5$ (evaluated here), and no choice of its three free values gives less than about 11\,\% for $ka\le3.5$. This Letter gives higher-order passive networks with controlled accuracy, in the form of a parallel network of $n+2$ branches with element values
from a constrained fit to the impedance given by the closed-form approximations of Ref.~\citenum{aarts2026pipe}. The network is passive by construction, reproduces the exact static end correction and the exact
low-frequency resistance, and its accuracy is controlled by the order $n$.

\section{Radiation impedance of the pipe}
With the reflection coefficient $R$ of the pipe mouth, referred to the mouth plane, the normalised radiation impedance is
$Z/\rho c=(1+R)/(1-R)$. The time dependence $e^{j\omega t}$ is used here, with $\omega=ck$; the sign of the reactance is then that of a mass, and $R$ and $Z$ of Ref.~\citenum{aarts2026pipe}, where $e^{-i\omega t}$ is used,
are the complex conjugates of those used here. The modulus $\abs{R}$ and the end correction $\ell$, with $R=-\abs{R}e^{-2jk\ell}$, follow from the LS integrals.\citep{Levine1948,aarts2026pipe}
Compact approximations of both, valid for $0<ka<\jone$, were given in Ref.~\citenum{aarts2026pipe}:
\begin{align}
  -\ln\abs{R}&\approx(ka)^2\,\frac{1+2\,ka+d_0\,(ka)^2}{2+d_1\,ka+d_2\,(ka)^2},
  \label{eq:Rfit}\\
  \frac{\ell}{a}&\approx\frac{\ell_0}{a}\left[1+\frac{q_1(ka)^2}{1+q_2ka+q_3(ka)^2}\right]
   +q_4\left[\sqrt{1-ka/\jone}-1+\frac{ka}{2\jone}\right],
  \label{eq:ellfit}
\end{align}
with $d_0=0.01395$, $d_1=4.045$, $d_2=2.243$, $q_1=-0.31706$, $q_2=1.0914$, $q_3=0.28302$ and $q_4=0.33439$. They give $Z/\rho c$ with a relative error below 0.08\,\% for $ka\le3.5$ and 0.23\,\% at the cut-off, and are used below as the data to which the network is fitted.
For $ka\to0$,
\begin{equation}
  \frac{Z}{\rho c}\approx\frac{(ka)^2}{4}+jka\,\frac{\ell_0}{a},\qquad\frac{\ell_0}{a}=0.612701\ldots,
  \label{eq:Zlow}
\end{equation}
where the resistance is half that of a baffled piston and $\ell_0$ is the static end correction.\citep{aarts2026pipe}
$Z/\rho c$ is not a rational function of $s=jka$: it contains a logarithmic term at low $ka$, in the same way as $\abs{R}\approx e^{-(ka)^2/2}\{1+\tfrac16(ka)^4[\ln(1/\gamma ka)+\tfrac{19}{12}]\}$
(LS Eq.~VII.1, with $\gamma=1.781$), and a square-root singularity of $\ell$ at the cut-off $ka=\jone$.\citep{aarts2026pipe}
No finite network of positive elements can reproduce these exactly, so the network below is an approximation, valid for $0<ka<\jone$. Beyond $\jone$ higher modes propagate and the plane-wave impedance
no longer applies.

\section{Network}
\begin{figure}[ht]\centering
\includegraphics[width=0.55\linewidth]{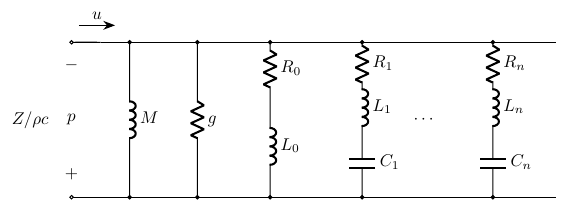}
\caption{Network for the radiation impedance of the unflanged pipe, from the point of view of the pipe ($p$ and $u$ are the pressure and volume velocity at the mouth plane, in normalised form). The mass $M=\ell_0/a$ and the conductance $g$ are in parallel with a resistance--inductance branch
and with $n$ series resistance--inductance--capacitance branches.}
\label{fig:net}
\end{figure}

The admittance $Y=\rho c/Z$ of the network of Fig.~\ref{fig:net} is
\begin{equation}
  Y(s)=\frac{1}{sM}+g+\frac{1}{R_0+sL_0}+\sum_{k=1}^{n}\frac{sC_k}{1+sR_kC_k+s^2L_kC_k},
  \label{eq:Y}
\end{equation}
with $s=jka$ and all quantities normalised: lengths by $a$, so that $M$ is a length, and frequencies by $c/a$. For $s\to0$ the branches of the sum vanish, and
$Z/\rho c=sM/(1+sMG+\ldots)$ with $G=g+1/R_0$. Equation~\eqref{eq:Zlow} is therefore reproduced exactly if
\begin{equation}
  M=\frac{\ell_0}{a},\qquad g+\frac{1}{R_0}=\frac{1}{4M^2}=0.665952,
  \label{eq:static}
\end{equation}
which leaves $g$ (with $R_0$ then fixed by Eq.~\eqref{eq:static}), $L_0$ and the $3n$ elements $L_k,R_k,C_k$ of the $n$ resistance--inductance--capacitance branches as free parameters.
The network contains $2n+2$ reactive elements. Because all elements are positive, $\operatorname{Re}Y(j\omega)\ge0$ and all poles lie in the left half-plane: the network is passive and stable
for every set of positive parameters, so the fit cannot produce a non-physical network. In physical units, with $Z_A=(\rho c/\pi a^2)\,Z/\rho c$ the acoustic impedance of the pipe mouth,
the elements are $L\rightarrow\rho L/(\pi a)$ (acoustic mass), $C\rightarrow\pi a^3C/(\rho c^2)$ (compliance) and $R\rightarrow\rho c\,R/(\pi a^2)$; the conductance $g$ is the reciprocal of a resistance of that kind.

\emph{Fit.} The free parameters were obtained by minimising the sum of the squares of the relative errors of $\operatorname{Re}Z$ and $\operatorname{Im}Z$ at about 1200 values of $ka$, between 0.01 and $\jone$, of $Z/\rho c$ computed from Eqs.~\eqref{eq:Rfit} and \eqref{eq:ellfit} (Levenberg--Marquardt, with positivity enforced by taking logarithms of the parameters). The solution for
order $n$ was started from random initial values and also from the solution for order $n-1$ with an added branch; the best of the converged solutions was kept.
Two designs were made for each $n$: A, fitted for $ka\le3.5$ only, and B, fitted over the whole range $0<ka<\jone$. The element values of B with $n=5$ are in Table~\ref{tab:el}; those of all other cases are in the supplementary material. Errors below are given with respect to the exact LS values.
Rounding the values of Table~\ref{tab:el} to five digits changes the maximum errors by less than 1\,\% of their value. The errors were checked at 167 further values of $ka$, not used in the fit, with exact LS values from independent integrations.

\begin{table}[ht]
\caption{Element values (normalised) of design B, $n=5$. Branch $k$ has the resonance $ka_k=(L_kC_k)^{-1/2}$. $M=\ell_0/a=0.612701$; $g=0.59981$; $R_0=15.120$ and $L_0=30.076$. Branch 5 is practically a lossless LC branch ($R_5\approx0$).}
\label{tab:el}
\begin{ruledtabular}
\small
\begin{tabular}{ccccc}
$k$ & $L_k$ & $R_k$ & $C_k$ & $ka_k$ \\
\colrule
1 & 3236.7 & 36.305 & $2.0987\times10^{-5}$ & 3.8368 \\
2 & 49.349 & 9.6663 & $1.3078\times10^{-3}$ & 3.9363 \\
3 & 0.57588 & 3.2449 & 0.10234 & 4.1192 \\
4 & 6.2299 & 9.0108 & $9.4467\times10^{-3}$ & 4.1221 \\
5 & 0.28908 & $5.6016\times10^{-7}$ & 0.034160 & 10.063 \\
\end{tabular}
\end{ruledtabular}
\end{table}

\section{Results}
\begin{figure}[ht]\centering
\includegraphics[width=0.62\linewidth]{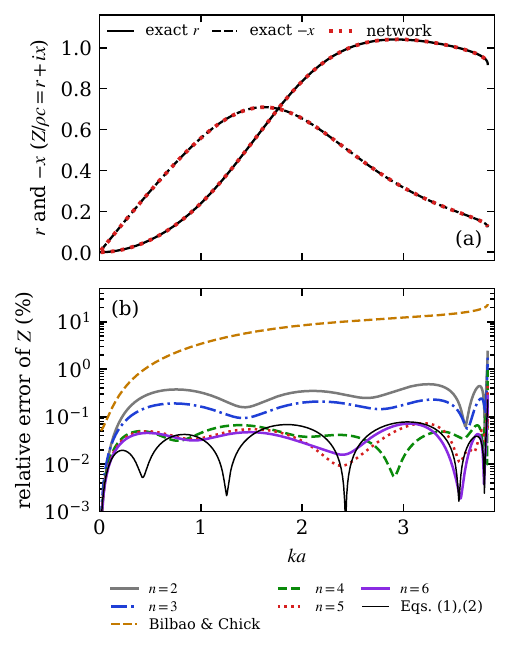}
\caption{(a) Resistance $r$ and reactance $-x$ ($Z/\rho c=r+jx$, with the sign convention of Ref.~\citenum{aarts2026pipe}, $e^{-i\omega t}$) of the pipe, exact and from design B with $n=5$; the curves for $n=2,\ldots,6$ coincide with it on this scale. (b) Relative error, with respect to the exact LS values, of $Z/\rho c$ of design B for $n=2,\ldots,6$, of Eqs.~\eqref{eq:Rfit} and \eqref{eq:ellfit} themselves (thin black line), and of the four-element circuit of Bilbao and Chick\citep{Bilbao2013} (dashed orange).}
\label{fig:Z}
\end{figure}

\emph{Accuracy.} Table~\ref{tab:err} gives the maximum relative errors of $Z/\rho c$ against the exact LS values, and Fig.~\ref{fig:Z} shows the impedance and the errors of design B. Errors are limited from below by those of Eqs.~\eqref{eq:Rfit} and \eqref{eq:ellfit} themselves, which are 0.08\,\% for $ka\le3.5$ and 0.23\,\% over the whole range. For design A the error for $ka\le3.5$ is 0.093\,\% for $n=3$ (8 reactive elements) and does not decrease further for larger $n$, because that limit has been reached; with respect to Eqs.~\eqref{eq:Rfit} and \eqref{eq:ellfit}, the error continues to decrease with $n$ (0.09\,\% for $n=3$ to 0.02\,\% for $n=6$). Design A is not constrained for $ka>3.5$ and is not recommended there. Design B has almost the same error for $ka\le3.5$ and covers the whole range:
for $n=5$ (12 reactive elements) the maximum error is 0.073\,\% for $ka\le3.5$ and 0.50\,\% for all $ka<\jone$, and 0.072\,\% and 0.28\,\% for $n=6$. For the network with $n=5$ the modulus of the reflection coefficient has a maximum relative error of 0.14\,\% ($ka\le3.5$) and 0.69\,\% (all $ka$), and the end correction a maximum absolute error of $4.4\times10^{-4}a$ and $4.2\times10^{-3}a$, compared with 0.021\,\% and $1.9\times10^{-3}a$ (whole range) for Eqs.~\eqref{eq:Rfit} and \eqref{eq:ellfit} themselves.
The error over the whole range is larger than for $ka\le3.5$ because of the singular behaviour at the cut-off. In design B the two branches with the lowest resonance frequencies, 3.837 and 3.936 for $n=5$, lie just above $ka=\jone=3.832$ and have a high quality factor ($Q=342$ and 20); they presumably account for the square-root cusp.

\begin{table}[ht]
\caption{Maximum relative error (\%) of $Z/\rho c$, against the exact LS values, of the networks with $n$ branches ($2n+2$ reactive elements), fitted to Eqs.~\eqref{eq:Rfit} and \eqref{eq:ellfit}: design A, fitted for $ka\le3.5$, and design B, fitted over the whole range $0<ka<\jone$, for $ka\le2$, for $ka\le3.5$ and (B) for all $ka<\jone$. Eqs.~\eqref{eq:Rfit} and \eqref{eq:ellfit} themselves have 0.08\,\% for $ka\le3.5$ and 0.23\,\% for all $ka<\jone$.}
\label{tab:err}
\begin{ruledtabular}
\small
\begin{tabular}{cc cc ccc}
 & & \multicolumn{2}{c}{A} & \multicolumn{3}{c}{B} \\
$n$ & reactive & $\le2$ & $\le3.5$ & $\le2$ & $\le3.5$ & $<\jone$ \\
\colrule
1 & 4 & 0.16 & 0.54 & 0.66 & 1.19 & 5.23 \\
2 & 6 & 0.15 & 0.31 & 0.37 & 0.48 & 2.30 \\
3 & 8 & 0.057 & 0.093 & 0.20 & 0.23 & 1.84 \\
4 & 10 & 0.051 & 0.092 & 0.066 & 0.066 & 0.95 \\
5 & 12 & 0.052 & 0.082 & 0.055 & 0.073 & 0.50 \\
6 & 14 & 0.056 & 0.081 & 0.047 & 0.072 & 0.28 \\
\end{tabular}
\end{ruledtabular}
\end{table}

\emph{Comparison with the piston and the cap.} The ladder for the baffled piston of Ref.~\citenum{aarts2026pist} reaches an error of $4\times10^{-4}$ up to $ka=5$ with 14 elements, and
its four-element network of Beranek and Mellow\citep{Beranek2019} is accurate to about 2\,\%; for the pipe, the four-element circuit of Bilbao and Chick has an error of 15\,\% for $ka\le3.5$, whereas 4 reactive elements ($n=1$) give 1.2\,\% for $ka\le3.5$ and 14 reactive elements ($n=6$) 0.07\,\% for $ka\le3.5$ and 0.28\,\% over the whole range. These numbers are not directly comparable, since the piston impedance is
analytic and its range ($ka\le5$) is not limited by a cut-off. For small $ka$ the pipe differs from the piston and the cap in the quantities of Eq.~\eqref{eq:Zlow}: the pipe has a mass of $0.6127$ (against $8/3\pi=0.8488$ for the baffled piston) and half the resistance $(ka)^2/4$ of the piston.\citep{aarts2026pipe,aarts2026pist,aarts2026cap}
The network of the pipe is a Foster-type (parallel) network, not a Cauer ladder as for the cap and the piston. After removal of the mass $M$ at $s=0$, the remaining admittance has the finite value $G=g+1/R_0$ at $s=0$, so that there is no further pole at $s=0$ to continue a ladder expansion about that point; and the continued-fraction coefficients about $s=\infty$ that I computed for the fitted rational functions are not all positive.

\emph{Limitations.} The element values come from a numerical fit and are not unique; the high-$Q$ branches near the cut-off are sensitive to rounding (five digits are needed, as noted above; with three digits the error up to the cut-off is 0.9\,\%). Random deviations of $\pm0.1\,\%$ ($\pm1\,\%$) in all elements, in 300 trials for $n=5$, design B, raise the maximum error to at most 0.16\,\% (1.1\,\%) for $ka\le3.5$ and 1.2\,\% (4.5\,\%) up to the cut-off. The network applies only for $ka<\jone$, and it inherits the errors of Eqs.~\eqref{eq:Rfit} and \eqref{eq:ellfit}, which a fit to the exact LS values would avoid (0.057\,\% for $ka\le3.5$ and 0.22\,\% over the whole range for $n=5$, design B).

\section{Conclusions}
The radiation impedance of an unflanged circular pipe, which is not a rational function of frequency, can be approximated for all $ka<\jone$ by a finite passive network of positive elements: a mass, a conductance and a resistance--inductance branch in parallel with $n$
resistance--inductance--capacitance branches. The network is passive and stable for any $n$, reproduces the exact static end correction $0.6127a$ and the low-frequency resistance $(ka)^2/4$, and
for $n=5$ (12 reactive elements) its error is 0.07\,\% for $ka\le3.5$ and 0.5\,\% up to the cut-off. Because it is fitted to the closed-form approximations of Ref.~\citenum{aarts2026pipe}, it can be computed without the LS integrals. Design A reaches 0.09\,\% for $ka\le3.5$ with $n=3$ (8 reactive elements), where design B needs $n=4$; design B covers the whole range up to the cut-off. The high-$Q$ branches near the cut-off are sensitive to rounding, so the element values should be used with at least five significant digits. The element values are given for $n=1,\ldots,6$ for two bandwidths, with code to evaluate them, in the supplementary material. Combined with passive tube models that include thermoviscous losses,\citep{christensen2024} it gives a passive circuit model of a finite open pipe, with the losses inside the tube and the radiation at the mouth; the LS impedance used here is inviscid, so viscous effects at the mouth itself are not included.

\begin{acknowledgments}
The author used an AI language model to assist with editing the English text and with checking the numerical results.
\end{acknowledgments}

\section*{Author Declarations}
\noindent\textit{Conflict of Interest.} The author has no conflicts to disclose.

\section*{Data Availability}
The data that support the findings of this study are available in the supplementary material (element values and code) and from the corresponding author upon reasonable request.

\bibliography{pipe_network}

\end{document}